\documentclass[sigconf, nonacm]{acmart}

\usepackage{pvldb}
\renewcommand{\vldbavailabilityurl}{https://github.com/DBXAI/TFA}
\usepackage{amsmath}
\usepackage{enumitem}
\usepackage[normalem]{ulem}
\usepackage{tikz}
\usepackage{xurl}
\usepackage[ruled,vlined,linesnumbered]{algorithm2e}
\SetAlgoNlRelativeSize{-1}
\SetAlFnt{\small}
\SetAlCapFnt{\small\bfseries}
\SetAlCapNameFnt{\small\bfseries}
\SetInd{0.4em}{0.8em}
\SetAlgoSkip{smallskip}
\begin{document}

\title[TFA: Adapting Tabular Foundation Models for Query Execution Time Prediction]{TFA: Adapting Tabular Foundation Models for Query\texorpdfstring{\\}{ }Execution Time Prediction}

\author{Dapeng Yin}
\affiliation{
  \institution{Renmin University of China}
  \country{}
}
\email{ydp@ruc.edu.cn}

\author{Xinyi Zhang}
\affiliation{
  \institution{Renmin University of China}
  \country{}
}
\email{xinyizhang.info@ruc.edu.cn}

\author{Tao Li}
\affiliation{
  \institution{China Telecom Cloud Technology}
  \country{}
}
\email{lit51@chinatelecom.cn}

\author{Xiao Zhang}
\affiliation{
  \institution{Renmin University of China}
  \country{}
}
\email{zhangxiao@ruc.edu.cn}

\author{Wei Lu}
\affiliation{
  \institution{Renmin University of China}
  \country{}
}
\email{lu-wei@ruc.edu.cn}

\begin{abstract}
Accurate query execution time prediction is important for effective database management.
However, we identify three limitations in existing methods: insufficient operator dependency modeling, overlooked configuration effects, and limited adaptability to changing database environments.
To overcome these limitations, we propose TFA, which adapts a pretrained tabular foundation model (PTFM) for query execution time prediction by incorporating query-specific execution modeling.
It employs lightweight tree-based models to predict operator execution behaviors and explicitly captures their dependencies through top-down propagation rules.
It also encodes database configurations and their interactions with query plans to capture configuration-dependent costs.
TFA integrates these database-specific features with a frozen PTFM, leveraging in-context learning (ICL) and  residual correction for execution time prediction.
To adapt to new environments, TFA incorporates labeled target queries into the PTFM's context without updating any model parameters. 
Extensive experiments show that TFA achieves the best prediction accuracy among representative baselines while maintaining competitive inference latency.
Cross-environment evaluations further demonstrate its effective adaptation across data scales, hardware instances and database schemas without model fine-tuning.
\end{abstract}

\maketitle

\pagestyle{\vldbpagestyle}

\begingroup
\small
\noindent\raggedright\textbf{Artifact Availability}\\
The source code, data, and/or other artifacts have been made available at \url{\vldbavailabilityurl}.\par
\endgroup

\section{Introduction}
\label{sec:introduction}

Accurate query execution time prediction is a key capability for effective database management.
It supports query scheduling, admission control, resource management~\cite{saxena2023autowlm,wu2024stage}, load balancing~\cite{mohanaraj2025qpp}, and provides  estimates for  query optimization~\cite{heinrich2025lcm}. Given a query and its plan, the goal is to predict its actual execution time before the query is executed.

To achieve this goal, existing learned cost models predict query execution time from
physical plans using diverse representations, including
operator-composition networks~\cite{marcus2019qppnet},
tree-aware attention~\cite{zhao2022queryformer,liang2024dace},
pipeline-level models~\cite{rieger2025t3}, and graph-based
representations~\cite{chang2026reqo}. Despite these advances,
accurately predicting query execution time remains challenging
due to insufficient modeling of operator execution dependencies
and configuration effects, as well as limited adaptability to
changing database environments.

\begin{figure}[!t]
  \centering
  \includegraphics[width=\linewidth]{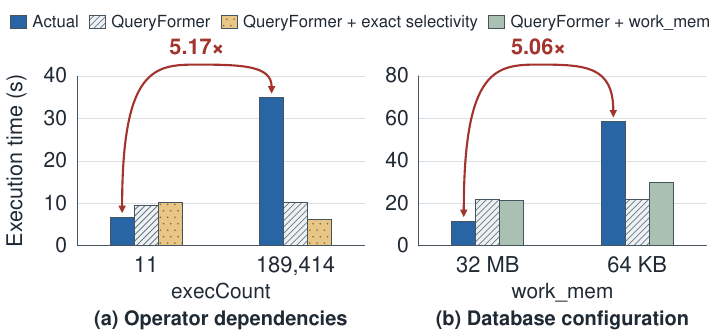}
  \Description{Two grouped bar charts show measured and predicted query execution times in seconds. In panel (a), the inner index scan runs 11 and 189414 times under the same database configuration. Median execution time rises from 6.74 to 34.87 seconds. QueryFormer predicts a small increase, while its exact-selectivity variant predicts a decrease. In panel (b), lowering work\_mem from 32 MB to 64 KB increases median execution time from 11.56 to 58.47 seconds. QueryFormer predicts the same time at both settings, and the variant trained with work\_mem predicts a smaller increase.}
  \caption{\textbf{Limitations of existing cost models in capturing operator execution dependencies and configuration effects}.  We compare actual and predicted query execution times under varying inner index scan \texttt{execCount} in JOB (a) and varying \texttt{work\_mem} settings in TPC-DS (b).}
  \label{fig:motivation}
\end{figure}

\textbf{C1. Inaccurate Operator Execution Modeling.}
Existing cost models encode operator cardinalities to
estimate the amount of work performed per execution.
However, an operator's cumulative workload also depends
on the number of times it executes, denoted as \texttt{execCount}
(reported as \texttt{loops} in PostgreSQL's
\texttt{EXPLAIN ANALYZE}).
Unlike cardinality estimation, which typically proceeds
bottom-up by deriving an operator's output cardinality
from its inputs, estimating \texttt{execCount}
requires modeling how execution requests propagate
from parents to children according to operator-specific
semantics.
For example, a Nested Loop's inner child is
invoked according to both the join's \texttt{execCount}
and its outer child's output cardinality, whereas
Materialize can reuse cached results to avoid repeated
child execution. 
However, existing methods
primarily encode operator cardinalities and plan features
without explicitly modeling these execution dependencies.
As shown in Figure~\ref{fig:motivation}(a), changing predicate
values in the same JOB template (\texttt{job\_j19a}) increases
the outer Hash Join's output from 11 to 189,414 rows, causing
the inner Index Scan's \texttt{execCount} to increase
accordingly, contributing to higher cumulative execution cost.
Notably, QueryFormer~\cite{zhao2022queryformer},
a strong baseline in recent evaluations~\cite{zhao2024comparative} of learned cost models, fails to capture most of this increase even when
provided with exact local predicate selectivities.
 These challenges call for explicit modeling
of the execution dependencies across
operators with diverse execution semantics.

\textbf{C2. Overlooked Configuration Effects.}
Existing methods often overlook the interactions between database
configurations and query plans. 
In particular, some database parameters are configurable at the session level, allowing different sessions to use different settings that directly affect query execution time. 
For example, whether a Sort or Hash
operator spills to disk depends not only on the available memory
(\texttt{work\_mem} and \texttt{hash\_mem\_multiplier}) but also on its
input size and operator-specific memory requirements. Moreover, different
operators exhibit distinct and  nonlinear responses to changes
in memory availability~\cite{DBLP:conf/vldb/DagevilleZ02}. As shown in Figure~\ref{fig:motivation}(b),
changing \texttt{work\_mem} from 32~MB to 64~KB for the same query, with
all other settings and the physical operator tree held fixed,
substantially increases its median execution time from 11.56~s to
58.47~s. QueryFormer~\cite{zhao2022queryformer} predicts the same
execution time of 21.64~s under both configurations, failing to capture
their configuration-dependent costs. Even when retrained with
\texttt{work\_mem} as the only additional feature, QueryFormer+ still largely underestimates the measured increase, calling to capture the interactions
between database configurations and query plans.

\textbf{C3. Limited Adaptability to Changing Environments.}
Adapting learned cost models to changing database
environments, such as different schemas, workloads and hardware, remains challenging due to distribution shifts. Existing approaches address this challenge through
cross-database training or target-specific adaptation.
For example, Zero-Shot Cost Models~\cite{hilprecht2022zeroshot}
leverage training data from multiple databases to generalize
to unseen ones, while DACE~\cite{liang2024dace} employs
LoRA to adapt its pretrained estimator to new hardware
environments. Gathering this data involves running workloads on real machines, taking several days to weeks. Moreover, pre-trained models still could struggle to generalize to new environments due to data distribution shifts, necessitating costly re-training for adaptation. In DACE's experiments, adapting to a new hardware environment involves re-executing approximately 190K queries to collect execution records for LoRA fine-tuning.
The key challenge is to  adapt cost models to new database environments with limited target-domain data, without requiring costly data collection and model retraining.

Recent advances in pretrained tabular foundation models (PTFMs)~\cite{jiang2026tabularsurvey} offer a promising opportunity to address this challenge. Through in-context learning, pretrained tabular models can learn to make predictions using sequences of labeled examples given in the input, without requiring further parameter updates.
This capability provides an alternative to training task-specific models or adapting model parameters for each new environment. However, general-purpose tabular models do not explicitly capture database-specific operator execution behaviors or configuration-dependent costs. Applying them to query execution time prediction therefore requires incorporating database-specific information into the prediction process.

To address these challenges, we propose TFA, a query execution time prediction framework
that combines database-specific execution modeling with tabular
foundation model adaptation.
First, rather than treating query execution as a single time-prediction task, TFA trains three lightweight tree-based models on historical execution records to predict operator output cardinalities, execution counts (\texttt{execCount}), and execution probabilities, capturing complementary aspects of operator execution behavior.
It further adjusts predicted \texttt{execCount} through top-down propagation along the plan tree, applying operator-specific rules to capture execution
dependencies (for \textbf{C1}). TFA also incorporates database configuration parameters and their interactions with physical plan characteristics to capture configuration-dependent
operator costs (for \textbf{C2}).
Second, TFA adapts a PTFM to query execution time prediction, tailoring its prediction strategy to Q-error and reducing inference overhead through task-specific optimizations. A tree-based residual correction model then combines the base predictions with operator-level execution predictions to output a final estimate. 
To adapt to new database environments, TFA incorporates
 labeled target-domain queries into the PTFM's context, leveraging its in-context
learning ability, without fine-tuning the its
pretrained parameters (for \textbf{C3}).

To the best of our knowledge, TFA is the first work to adapt a PTFM for query
execution time prediction.
By leveraging the in-context learning capability of PTFMs, TFA
enables effective adaptation to new database environments with substantially  fewer labeled target-domain queries than existing approaches.
The main contributions  are listed as follows:

\begin{itemize}[leftmargin=*]
    \item \textbf{Explicit operator dependency modeling.}
    We identify \texttt{execCount} as an important factor beyond operator cardinalities in determining  query execution time, and combine learning-based \texttt{execCount} prediction with operator-specific adjustment rules to capture dependencies along the query plan.

    \item \textbf{Configuration-aware query representation.}
   We identify database configurations as another key factor in query execution time prediction and encode their interactions with query plans to capture configuration-dependent operator costs.

    \item \textbf{Tabular foundation model adaptation.}
    We integrate a pretrained tabular foundation model through in-context learning with lightweight tree-based models, enabling adaptation with limited labeled target-domain queries.
    \item \textbf{Comprehensive evaluation.}
    We evaluate TFA on four benchmark workloads and across diverse transfer scenarios, including schema, scale, and hardware transfers.
    Results demonstrate its effectiveness in both prediction accuracy and inference efficiency.
\end{itemize}
\begin{figure*}[t]
  \centering
  \includegraphics[width=0.9\textwidth]{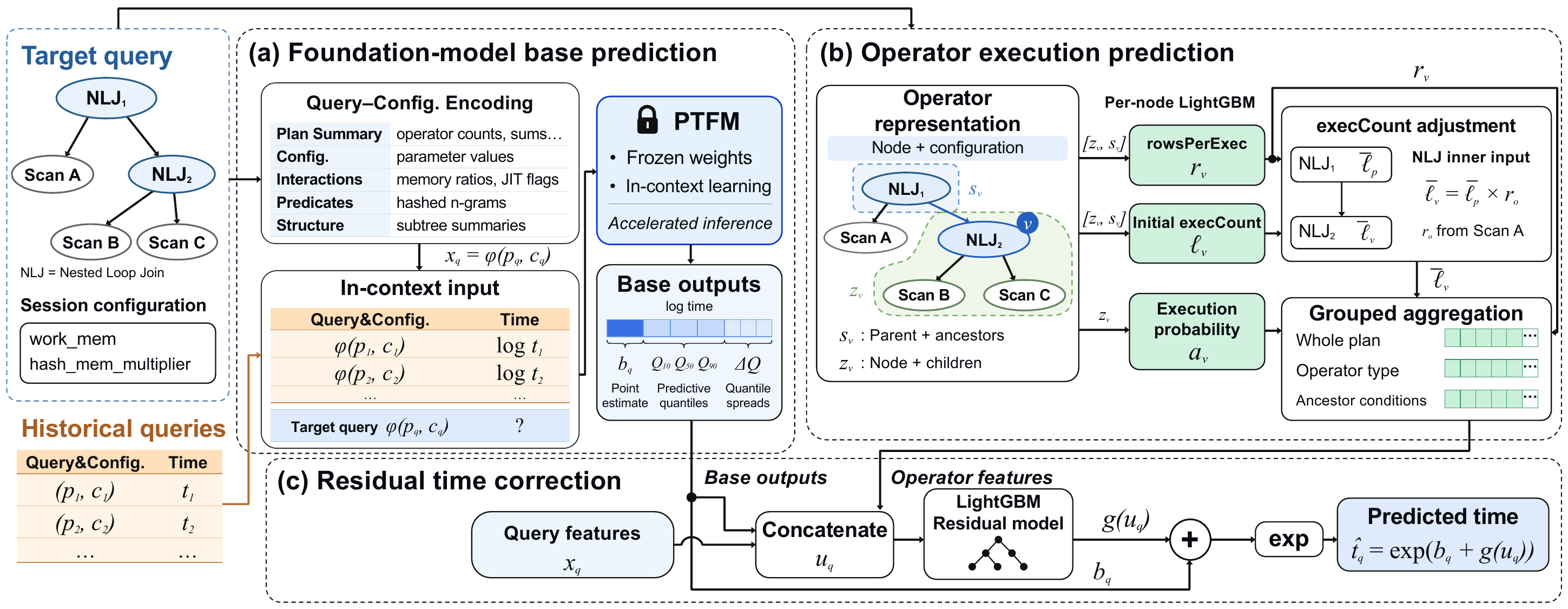}
  \Description{The query plan and database configuration provide the prediction inputs. A frozen tabular model uses historical examples to predict a base execution time. Three operator models predict rowsPerExec, execCount, and Execution Probability. TFA adjusts execCount according to how parents read rows from their children. TFA aggregates the three quantities into grouped operator features and combines them with the base prediction and query features to refine the base execution time prediction.}
  \caption{TFA's workflow for query execution time prediction}
  \label{fig:overview}
\end{figure*}
\section{Preliminary}
\label{sec:preliminary}

\subsection{Operator Execution Quantities}

An operator's cumulative execution workload depends on
both how many times it executes and how many rows it
produces per execution. TFA characterizes operator
execution using three complementary quantities.

First, \texttt{execCount} denotes the number of times an operator
executes during a query. It captures execution frequency,
which is distinct from the operator's output cardinality.
TFA learns to predict \texttt{execCount} using historical
\texttt{Actual  Loops} as supervision.

Second, \texttt{rowsPerExec} denotes the average number of
output rows produced by an operator per execution.
It determines how many rows its parent processes per
execution and helps estimate the execution counts of
dependent operators, such as the inner child of a Nested Loop.
TFA learns to predict \texttt{rowsPerExec} using historical
\texttt{Actual Rows} as supervision.

Third, \texttt{execProb} estimates the probability
that an operator executes at least once during a query.
Unlike \texttt{execCount}, which predicts the number of
executions, it directly models whether the operator is
executed. TFA learns this probability using the binary
label $\mathbb{I}(\texttt{Actual Loops}>0)$ and uses it
as a complementary feature in residual correction.

These quantities are related through operator-specific execution semantics.
For example, the \texttt{execCount} of a Nested Loop's
inner child depends on both the Nested Loop's \texttt{execCount} and the  \texttt{rowsPerExec} of its outer child.
In contrast, Materialize reuses stored results across repeated requests, while Memoize maintains parameter-keyed caches to avoid repeated child executions. Append, in turn, may invoke only selected children due to partition pruning.
Thus, \texttt{execCount} cannot always be accurately derived from \texttt{rowsPerExec} of other operators based on fixed rules alone. 
TFA therefore combines learning-based \texttt{execCount} prediction with rule-based adjustments to capture these dependencies.

\subsection{Related Work}
\label{sec:related-work}

\textbf{Query Plan Representation and Modeling.} Flattened representations
summarize a variable-size plan in a fixed-length input~\cite{yuan2020avgdl}.
LIO~\cite{ye2026lio} and T3~\cite{rieger2025t3} use tree ensembles with plan-
and pipeline-level features, respectively. E2E-Cost~\cite{sun2019e2ecost} uses
recurrent units to compose operators along the tree,
QPPNet~\cite{marcus2019qppnet} uses operator-specific neural units, and
Bao~\cite{marcus2021bao} uses tree convolutions for plan selection.
QueryFormer~\cite{zhao2022queryformer} models dependencies with tree-biased
attention. Graph Transformers~\cite{lyu2025graph} and Reqo~\cite{chang2026reqo}
also learn interactions between nodes. DACE~\cite{liang2024dace} adds
supervision from measured subplan times. Comparative evaluations document how
the choice of representation and predictor affects
performance~\cite{zhao2024comparative}. Other approaches retain database cost
formulas and learn unit costs~\cite{wu2013predicting} or configuration-dependent
parameters~\cite{yang2023paramtree}. 
In contrast, TFA identifies and captures two overlooked factors in query execution time prediction: the execution counts of individual operators with propagation along the plan tree, and the effect of database configurations.

\noindent\textbf{Pretraining and Adaptation.} Zero-Shot~\cite{hilprecht2022zeroshot}
studies execution time prediction across databases, and TATA~\cite{zhao2025tata}
transfers plan representations across tasks. Database foundation models pretrain
data and plan encoders for tasks including cardinality and execution time
prediction~\cite{wehrstein2025foundation}. Beyond cost estimation, meta-learning also supports adaptation for learned database operations to changes in data and workloads~\cite{zhu2025flair}. 
TFA instead adapts a pretrained tabular foundation model to query execution time prediction, using historical execution times as context labels and operator-level predictions for residual correction.

\subsection{Pretrained Tabular Foundation Models}

Pretrained tabular foundation models (PTFMs) are pretrained on diverse tabular tasks to learn generalizable input-output relationships. 
They leverage in-context learning at
inference time, using attention over labeled context samples
to infer task-specific relationships and predict new targets
in a single forward pass without updating pretrained parameters.
TabPFN~\cite{hollmann2025accurate} demonstrated
strong accuracy on small tabular datasets. TabICL~\cite{qu2025tabicl} extended
in-context learning to larger classification datasets, and
TabICLv2~\cite{qu2026tabiclv2} supports regression with predictive quantiles.
TFA adopts TabICLv2 as its base predictor, leveraging historical query execution records for in-context learning. It further incorporates database-specific operator execution modeling to refine execution time predictions and support adaptation to new database environments without updating pretrained parameters.

\section{Method Overview}
\label{sec:overview}
Figure~\ref{fig:overview} illustrates the architecture of TFA, which combines tabular foundation model adaptation with operator-level execution modeling for query execution time prediction. Given a target query's physical plan and configuration, TFA generates a base execution time estimate and refines it using predicted operator execution behaviors. It consists of three components: (a) PTFM-based prediction, (b) operator execution modeling, and (c) residual time correction.

\noindent\textbf{(a) PTFM-based Prediction.}
TFA first constructs a fixed-dimensional query representation from the physical plan and session configuration. The representation captures five groups of features: plan summaries, database configuration, plan--configuration interactions, predicates, and plan structure. For in-context learning, TFA combines the target query representation with historical query representations and their measured execution times. The PTFM uses these labeled historical queries as context to predict the target query's execution time without updating its pretrained parameters. 
It produces a base log-time estimate $b_q$, together with predictive quantiles and their spreads, which characterize the predicted time distribution.

\noindent\textbf{(b) Operator Execution Prediction.}
To capture execution behavior at the operator level, TFA represents each plan node using two feature vectors: $z_v$, encoding the node and its direct children, and $s_v$, encoding its parent and ancestors. Three per-node LightGBM models predict the average output rows per execution (\texttt{rowsPerExec}), the initial execution count (\texttt{execCount}), and the execution probability. TFA then adjusts the predicted \texttt{execCount} through top-down propagation according to operator-specific execution semantics. 
The adjusted execution counts and other operator predictions are subsequently aggregated at the whole-plan, operator-type, and ancestor-condition levels to form grouped operator features.

\noindent\textbf{(c) Residual Time Correction.}
TFA concatenates the query representation, the  base prediction features, and the grouped operator features as input to a LightGBM residual model. Rather than predicting execution time from scratch, the model learns to correct the base prediction using operator-specific information.  It is trained to predict the residual between the measured log execution time and the base log-time estimate. By learning residuals in the log-time space, TFA applies the learned correction multiplicatively to the base prediction, preserving its estimated execution-time scale while adapting to query-specific deviations.

\noindent\textbf{Model Training.}
TFA trains the three operator models using historical execution records, with \texttt{Actual Rows} and \texttt{Actual Loops} providing supervision for \texttt{rowsPerExec} and \texttt{execCount}, respectively, and the binary label $\mathbb{I}[\texttt{Actual Loops}>0]$ supervising execution probability. The PTFM parameters remain frozen, while historical query records provide labeled context for in-context prediction. The residual model is trained using the difference between measured log execution times and base log-time predictions as the residual target. It adopts a Q-error-oriented cosh loss to penalize multiplicative prediction errors.

\noindent\textbf{Adaptation to New Database Environments.}
To adapt to a new database environment, TFA incorporates labeled target-domain queries into the foundation model's in-context examples. Although fine-tuning the lightweight tree-based models could further improve prediction accuracy, our experiments show that reusing both the PTFM and lightweight tree-based models without parameter updates already achieves strong performance with only a small number of labeled target-domain queries. We therefore avoid fine-tuning either model to keep the adaptation process simple.

\section{PTFM-Based Prediction}

TFA encodes physical plans of different sizes and their database
configurations as fixed-length feature vectors for a frozen PTFM
(Section~\ref{sec:base-features}). It derives a base log-time estimate by
minimizing mean Q-error over the predicted log-time quantiles and reduces
inference overhead by reusing computations across queries
(Section~\ref{sec:base-prediction}).

\subsection{Query Representation}
\label{sec:base-features}

TFA summarizes the physical plan $\mathcal{T}_q$ and configuration of query $q$ in a fixed-length vector $x_q$. Five feature groups accommodate plans of different sizes.

\textbf{Plan summaries.} To capture estimated work by operator type, TFA records the node count, sum and maximum of \texttt{Plan Rows}, total estimated output bytes, and sum of \texttt{Total Cost}. For each operator type, TFA estimates total output bytes by summing the per-node products of \texttt{Plan Rows} and \texttt{Plan Width}. Absent types contribute zeros. TFA also records the root's \texttt{Plan Rows}, \texttt{Plan Width}, \texttt{Startup Cost}, and \texttt{Total Cost}, plus plan node count and maximum depth.

\textbf{Database configuration.} The session configuration can affect a query’s execution time even when its physical plan stays the same. TFA records 30 session parameter values in effect for each query, keeping numerical values and assigning categorical IDs from the training set, with zero for unseen categories.

\begin{figure}[t]
  \centering
  \includegraphics[width=\linewidth]{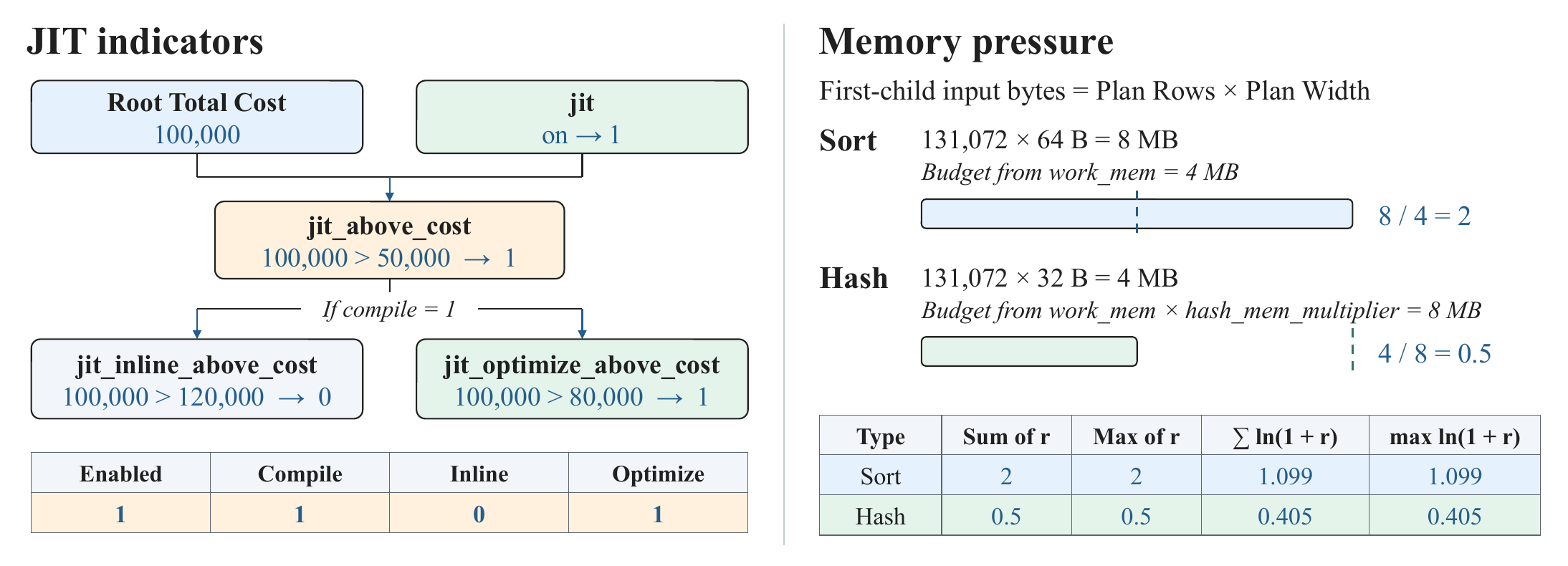}
  \caption{Deriving JIT indicators and memory pressure features from plan estimates and database configuration.}
  \Description{The left panel compares a root total cost of 100,000 with the JIT thresholds and gives four indicators: enabled, compile, inline, and optimize. The right panel estimates input bytes from the first child. The estimated sort and hash inputs yield ratios of 2 and 0.5 relative to their budgets. A table shows the sum and maximum of the raw and log-transformed ratios for each type.}
  \label{fig:plan-configuration-interactions}
\end{figure}

\textbf{Plan--configuration interactions.} The estimated plan cost and the session configuration together affect whether a query uses JIT compilation.
Whether a sort or hash operator spills to disk depends on its input size and memory budget.
TFA encodes these interactions in twelve features (Figure~\ref{fig:plan-configuration-interactions}).
Four binary indicators record JIT enablement and the conditions for compilation, inlining, and optimization.
The compilation indicator is one when JIT is enabled and the root’s \texttt{Total Cost} exceeds the nonnegative \path{jit_above_cost} threshold.
If the indicator is one, TFA applies the same cost test separately to the nonnegative thresholds for inlining and optimization.
The other eight features summarize memory pressure.
For each sort or hash node, TFA multiplies the first child’s \texttt{Plan Rows} and \texttt{Plan Width} to estimate input bytes, then divides by the memory budget to obtain the ratio $r$.
The budget is \path{work_mem} for sorting and \path{work_mem} times \path{hash_mem_multiplier} for hashing~\cite{postgresql13workmem}.
For sort and hash nodes separately, TFA records the sum and maximum of $r$ and of the per-node values $\ln(1+r)$.
For each operator type, the sum and maximum help distinguish a single large memory pressure ratio from several moderate ratios.

\textbf{Predicates.} Plans with similar row estimates can still have predicates with different columns, operators, or constants.
TFA represents predicate text from the physical plan as a fixed-length vector.
For each node, TFA concatenates the available text from predicate fields such as \texttt{Filter} and \texttt{Index Cond}.
It encodes the text in UTF-8 and hashes overlapping three-byte fragments into 32 buckets~\cite{bojanowski2017subword,weinberger2009feature}.
TFA normalizes the bucket counts within each node to obtain frequencies.
It then averages the frequency vectors across all plan nodes to form the query-level vector.
Nodes without predicates contribute zero vectors.

\textbf{Plan structure.} An operator’s position in the plan tree affects how much work it performs.
A \texttt{Limit} can stop reading its input early, \texttt{Materialize} and \texttt{Memoize} can reuse results, and a \texttt{Nested Loop} can run its inner branch repeatedly.
TFA summarizes the parts of the physical plan associated with these behaviors using 108 features in four groups.

First, TFA selects subtree roots using criteria such as operator type and subplan relationships.
It summarizes the size, estimated row count, and estimated cost of each subtree, then aggregates these statistics by criterion.
Second, TFA counts nodes below selected operators or subplans and in nested-loop inner branches.
A node covered by multiple subtrees counts only once within each category.
Third, to account for potential repeated work in a \texttt{Nested Loop}, TFA uses the outer child’s \texttt{Plan Rows} to scale the inner branch’s total \texttt{Plan Rows} and \texttt{Total Cost}.
Finally, TFA summarizes common table expression references, one-time filter lengths, and numbered parameter occurrences.

\subsection{Query-Aware In-Context Learning }
\label{sec:base-prediction}

PTFMs offer strong in-context learning capabilities, enabling prediction on new tasks using labeled examples without updating pretrained parameters. We adopt TabICLv2~\cite{qu2026tabiclv2} as the base predictor. However, directly applying a general-purpose tabular foundation model to query execution time prediction presents two challenges. First, its default point prediction strategy is not tailored to our prediction objective. Second,
its inference pipeline incurs substantial overhead from
repeated feature processing and computation over historical examples. TFA addresses these challenges by adapting the point prediction strategy and optimizing the inference pipeline for query execution time prediction.

\noindent\textbf{In-Context Learning Mechanism.}
TabICLv2 keeps its pretrained parameters frozen and performs in-context learning (ICL) using labeled examples as context. Given a target instance with feature representation $x_q$, it predicts the target distribution based on the representations and labels of historical examples. To improve prediction robustness, TabICLv2 employs multi-view ensembling, where each view applies a feature-column permutation and a value transformation consistently to historical examples and the target instance. It generates diverse feature permutations through Latin-square feature shuffling and combines them with different numerical transformations. For each view, TabICLv2 processes the input through four stages: (1) column encoding, which uses information derived from historical columns to encode feature values; (2) row encoding, which combines column embeddings into an instance representation; (3) ICL, which uses the instance representation and labeled context to predict the target distribution; and (4) quantile preparation, which sorts the predictions and aligns them to common probability levels. TabICLv2 aggregates predictions across views to obtain a predictive quantile distribution. Its default point estimate is the average of the predicted quantiles, approximating the conditional mean.

\noindent\textbf{Q-error-Oriented Point Prediction.}
Query execution times can span several orders of magnitude, making relative errors more informative than absolute errors~\cite{DBLP:journals/pvldb/MoerkotteNS09}. TFA therefore uses log-transformed execution time as the prediction target to reduce scale variations. Each historical query is represented by a feature vector $x_i$ from Section~\ref{sec:base-features} and a label $y_i=\log t_i$, where $t_i$ is its measured execution time. Given a target query with representation $x_q$, TabICLv2 predicts the distribution of log execution time using labeled historical queries as in-context examples.
To obtain a point estimate from the predicted distribution, TabICLv2 averages the predicted quantiles across probability levels and ensemble views. However, this estimate does not directly minimize Q-error and may result in suboptimal query execution time estimates. 
TFA instead derives a base log-time estimate $b_q$ that minimizes the mean Q-error over the predicted distribution. 
It first averages the predicted quantiles across views at
each probability level $\alpha_j$ to obtain
$\widehat Q_q(\alpha_j)$, where $j=1,\ldots,K$ indexes
the $K$ quantile levels, and then minimizes the mean Q-error over the aggregated quantiles to obtain the base log-time estimate $b_q$:
\begin{equation}
b_q=\operatorname*{arg\,min}_{z}\frac{1}{K}
       \sum_{j=1}^{K}
       \exp\!\left(\left|z-\widehat Q_q(\alpha_j)\right|\right).
\label{eq:base-time-decision}
\end{equation}
The resulting base execution time estimate is $\exp(b_q)$. In addition to this point estimate, TFA derives seven features from the predictive quantiles for residual correction in Section~\ref{sec:time-correction}: $b_q$, the 10th, 50th, and 90th percentile estimates and their three pairwise widths. These features capture both the predicted execution-time level and the spread of its distribution.

\noindent\textbf{Inference Optimization.}
Although TabICLv2 provides effective in-context prediction, its inference pipeline involves repeated feature processing and computation over historical examples. TFA exploits the structural regularities of query execution time prediction to eliminate redundant computation and reduce memory accesses across the prediction pipeline.

\textit{\uline{Task-aware view selection.}}
Multi-view prediction improves prediction robustness but
requires a separate forward pass for each view, repeating feature encoding and ICL computation. Unlike general-purpose tabular prediction across diverse and unknown schemas, TFA uses a task-specific feature representation with predefined feature semantics. This allows view configurations to be selected for query execution time prediction rather than retaining numerous permutations for arbitrary input schemas.
TFA retains two views with different feature-column
permutations, both applying the Yeo--Johnson power
transformation, which  helps handle skewed
features. Both views preserve the complete query representation. 
TFA selects feature-column permutations based on validation performance, reducing repeated inference computation while largely preserving prediction accuracy.

\textit{\uline{Feature encoding optimization.}}
The fixed feature schema allows TFA to identify feature
group mappings and position-dependent computations
before inference. In column encoding, TabICLv2 gathers
feature values for each group and writes them to GPU
memory before reading them back to compute the column
encoder's input vectors. TFA fuses feature gathering and
input-vector computation into a single GPU operation,
eliminating these intermediate memory transfers. In row
encoding, TFA precomputes coefficients determined by
feature positions and reuses them across queries.

\textit{\uline{Historical context reuse.}}
Multiple incoming queries share the same labeled
historical context during inference. TFA precomputes
attention scaling factors in each layer that depend
only on the number of historical queries and reuses
them for subsequent queries. It also reuses the
historical key--value (KV) cache for ICL. To reduce
memory usage and access costs, TFA stores the cache
in FP8 instead of FP16, reducing storage per value
from two bytes to one. Furthermore, TFA fuses the
final feed-forward network operation with the
subsequent residual addition to reduce intermediate
GPU memory reads and writes.

\SetKwFunction{Adjust}{Adjust}

\begin{algorithm}[t]
\small
\caption{Recursive Top-down \texttt{execCount} Adjustment}
\label{alg:exec-adjustment}

\KwIn{Plan tree $T=(V,E)$, predicted \texttt{execCount} $\{\ell_v\mid v\in V\}$,
predicted \texttt{rowsPerExec} $\{r_v\mid v\in V\}$}
\KwOut{Adjusted \texttt{execCount}
$\{\bar{\ell}_v\mid v\in V\}$}

$\bar{\ell}_{root}\gets 1$\;
\Adjust{$root$}\;
\Return $\{\bar{\ell}_v\mid v\in V\}$\;

\SetKwProg{Fn}{Function}{:}{}
\Fn{\Adjust{$v$}}{
    \ForEach{child $u$ of $v$}{
        \If{$v\in\mathcal{V}_{stop}$}{
            $\bar{\ell}_w\gets\ell_w$,
            $\forall w\in\operatorname{Subtree}(u)$\;
            \label{line:stop}
        }
        \ElseIf{$(v,u)\in\mathcal{E}_{keep}$}{
            $\bar{\ell}_u\gets\ell_u$\;
            \label{line:keep}
            \Adjust{$u$}\;
        }
        \ElseIf{$v$ is Nested Loop and $u$ is its inner child}{
            $\bar{\ell}_u\gets\bar{\ell}_v\cdot r_o$\;
            \label{line:nlj}
            \Adjust{$u$}\;
        }
        \Else{
            $\bar{\ell}_u\gets\bar{\ell}_v$\;
            \label{line:inherit}
            \Adjust{$u$}\;
        }
    }
}
\end{algorithm}

\section{Operator Execution Modeling}
\label{sec:node-prediction}
\label{sec:operator-refinement}

How a parent operator reads its inputs can determine how often its children
execute. TFA predicts execution behavior at each plan node
(Section~\ref{sec:operator-inputs}), adjusts \texttt{execCount} using operator
execution semantics, and aggregates the predictions into grouped operator
features for residual correction
(Section~\ref{sec:semantic-aware-enhancement}).

\subsection{Operator Representation and Prediction}
\label{sec:operator-inputs}

\noindent\textbf{Operator Representation.}
TFA represents each node $v$ in the physical plan with two feature vectors.

\textbf{Local features ($z_v$).} This vector describes the node and summarizes the inputs from its direct children. It includes \texttt{Plan Rows}, \texttt{Plan Width}, \texttt{Startup Cost}, \texttt{Total Cost}, configuration values, and sort and hash memory ratios, which are set to zero when inapplicable. It also includes the predicate frequencies from Section~\ref{sec:base-features} and flags that record where predicate text appears, such as in \texttt{Index Cond} or \texttt{Filter}. TFA assigns operator, relation, and index IDs from the training set and uses zero for missing or unseen names. The node's depth and the parent's index in the plan's preorder traversal describe the node's position in the tree. Parallel awareness, inner uniqueness, and planned worker count describe its execution properties. TFA summarizes the direct children by their count, sum of \texttt{Plan Rows}, maximum \texttt{Plan Width}, and total estimated bytes.

\textbf{Parent and ancestor features ($s_v$).} This vector describes the operators that can limit, reuse, or repeatedly request the node's output. TFA records the direct parent's operator, relation, and index IDs, its optimizer estimates (\texttt{Plan Rows}, \texttt{Plan Width}, \texttt{Startup Cost}, and \texttt{Total Cost}), and a flag indicating whether the node has a parent. TFA also counts \texttt{Limit}, \texttt{Materialize}, \texttt{Memoize}, and \texttt{Nested Loop} ancestors and ancestors with a \texttt{One-Time Filter}. For the root node, $s_v$ is the zero vector.

Given the node representations $[z_v,s_v]$, TFA trains three LightGBM models~\cite{ke2017lightgbm} to capture complementary aspects of operator execution behavior. 
A \texttt{rowsPerExec} regressor learns the log-space
residual between actual output rows and the optimizer's
\texttt{Plan Rows} estimate, using the latter as a baseline
to capture cardinality estimation errors. An
\texttt{execCount} regressor predicts the logarithm of
one plus the actual execution count, $\log(1+L_v)$, to
accommodate the wide range of execution frequencies while
preserving zero-count cases. Complementarily, an \texttt{execProb} classifier predicts the probability
that an operator executes at least once, explicitly
capturing execution occurrence.

\noindent\textbf{Operator Model Training and Inference.}
For each node $v$, let $P_v$, $R_v$, and $L_v$ denote
the optimizer's \texttt{Plan Rows}, \texttt{Actual Rows},
and \texttt{Actual Loops}, respectively. The training
targets of the two regressors are defined as:

\begin{equation}
\delta_v = \log(1+R_v)-\log(1+P_v), \qquad c_v = \log(1+L_v).
\label{eq:operator-targets}
\end{equation}
The \texttt{rowsPerExec} regressor is trained on nodes
with positive $L_v$, including those that execute but
return zero rows. The \texttt{execCount} regressor uses
all plan nodes, including those that are never executed.
Both regressors minimize squared error.
At inference, TFA converts the two regressors' outputs
into predicted \texttt{rowsPerExec} $r_v$ and initial
\texttt{execCount} $\ell_v$ using Eq.~(2). The Execution
Probability classifier is trained with the binary label
$\mathbb{I}[L_v>0]$ and binary cross-entropy loss.
At inference, it outputs $a_v\in[0,1]$, estimating the probability that node $v$ executes at least once.

\begin{figure}[t]
  \centering
  \includegraphics[width=0.45\textwidth]
  {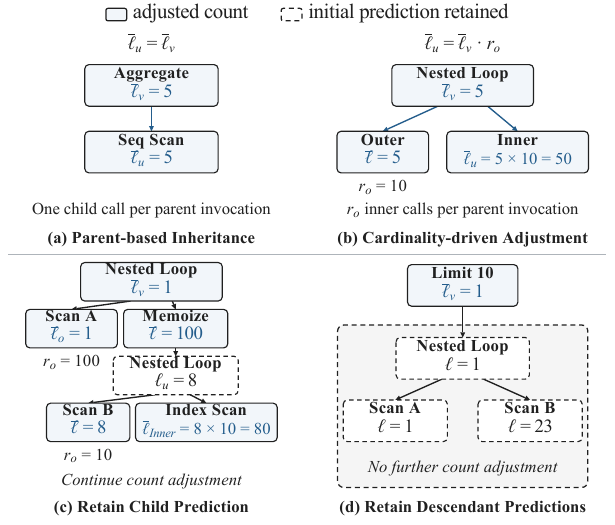}
  \caption{Illustration of top-down \texttt{execCount} adjustment rules. Solid and dashed boxes denote adjusted counts and retained model predictions, respectively.}
  \label{fig:adjust}
\end{figure}

\subsection{Semantic-Aware Enhancement}
\label{sec:semantic-aware-enhancement}

\noindent\textbf{Top-down \texttt{execCount} adjustment.}
Although the operator models incorporate parent, ancestor, and child features to learn execution dependencies, some parent--child invocation relationships are explicitly determined by database execution semantics, which need not be learned solely from historical data. TFA therefore complements learned predictions with rule-based adjustments, explicitly enforcing deterministic invocation relationships while retaining model predictions when execution counts cannot be reliably derived from their parents. 

\underline{\textit{Initialization and traversal.}}
Algorithm~\ref{alg:exec-adjustment} presents the recursive adjustment procedure.
Each query execution starts from the root of the main plan exactly once. TFA therefore initializes the root's adjusted execution count to one and traverses the plan in a top-down manner. For each node $v$, let $\ell_v$ denote its initial predicted execution count and $\bar{\ell}_v$ the adjusted count used in subsequent aggregation.

\underline{\textit{Rule-based adjustment.}}
TFA applies two types of rule-based adjustments based on operator execution semantics. First, as shown in Figure~\ref{fig:adjust}(a), for parent--child relationships where each parent invocation triggers exactly one child invocation, the child inherits the parent's adjusted execution count, i.e., $\bar{\ell}_u=\bar{\ell}_v$ (Lines~\ref{line:inherit}). Second, as shown in Figure~\ref{fig:adjust}(b), for the inner child of a Nested Loop, each outer row triggers an inner execution. Its adjusted execution count is therefore determined by both the Nested Loop's adjusted execution count and the outer child's predicted \texttt{rowsPerExec} $r_o$, i.e., $\bar{\ell}_u=\bar{\ell}_v\cdot r_o$ (Lines~\ref{line:nlj}).

\underline{\textit{Retaining model predictions.}}
When execution counts cannot be reliably derived through rule-based propagation, TFA retains the model's initial predictions. Depending on the scope of the affected execution behavior, it applies two strategies:

\begin{itemize}[leftmargin=*]
    \item \textit{Retaining a child's prediction.}
    As shown in Figure~\ref{fig:adjust}(c), for some operators, the child's execution count cannot
be reliably derived from the fixed rules.
Materialize and Memoize may reuse cached results, so
their children execute only when results need to be
materialized or a cache miss occurs. For Hash Join,
the Hash child builds the hash table, whose execution
frequency depends on hash table construction and
rebuilding. Similarly, InitPlan entries are evaluated
on demand, whereas SubPlan entries may be repeatedly
invoked or skipped depending on outer parameters and
expression evaluation. Append may also invoke only
selected members due to partition pruning. TFA therefore
retains the child's model prediction while continuing
to adjust its descendants.
We define $\mathcal{E}_{keep}$ as the set of such
parent--child edges, including Hash Join--Hash edges,
edges from Materialize and Memoize operators to their
children, as well as Append--Member, InitPlan, and
SubPlan edges. For each $(v,u)\in\mathcal{E}_{keep}$,
TFA sets $\bar{\ell}_u=\ell_u$ and recursively processes
$u$ (Line~\ref{line:keep}).

    \item \textit{Retaining subtree predictions.}
    As shown in Figure~\ref{fig:adjust}(d), some operators can affect the execution of their entire descendant subtrees, making ordinary parent--child invocation rules unreliable even for operators nested deeper in the subtree. For example, Limit may terminate execution early, Gather and Gather Merge involve parallel execution, and a One-Time Filter may prevent its child subtree from executing. TFA therefore defines $\mathcal{V}_{stop}$ as the set of such operators, including Limit, Gather, Gather Merge, and operators with a One-Time Filter. When encountering a node $v\in\mathcal{V}_{stop}$, TFA retains the initial predictions of all nodes in the affected subtrees rooted at its children, without further adjustment (Line~\ref{line:stop}).
\end{itemize}

\noindent\textbf{Grouped Aggregation.}
The operator models predict execution behavior for each plan node, but query plans contain varying numbers of nodes. TFA therefore aggregates these node-level predictions into fixed-length query-level features at three complementary levels:  (1) \textit{Whole plan}: a single group containing all nodes in the plan; (2) \textit{Operator type}: one group for each operator type observed in the training set, containing all nodes of that type; and (3) \textit{Ancestor condition}: one group for each ancestor condition, with a node included in every group whose condition it satisfies. The five ancestor conditions correspond to having a \texttt{Limit}, \texttt{Materialize}, \texttt{Memoize}, or \texttt{Nested Loop} ancestor, or an ancestor with a \texttt{One-Time Filter}.

\textit{\uline{Computing features for each group.}} For each nonempty group $G$ with $n$ nodes, TFA compares the mean execution probability, total adjusted execution count, and cumulative output rows and bytes with reference values. A node's cumulative output rows are estimated by $r_v\bar\ell_v$. Multiplying by its estimated bytes per row $w_v$ (\texttt{Plan Width}) gives cumulative output bytes. The reference assumes that every node in the group runs once with certainty and returns the $P_v$ rows given by \texttt{Plan Rows}. TFA computes a difference for execution probability and log ratios for the other quantities after adding one to both values. All sums are over $v\in G$.

\begin{equation}
\begin{alignedat}{2}
 D_a&=\frac{1}{n}\sum a_v-1, \qquad &
 D_\ell&=\log\frac{1+\sum\bar\ell_v}{1+n},\\
 D_r&=\log\frac{1+\sum r_v\bar\ell_v}{1+\sum P_v}, &
 D_b&=\log\frac{1+\sum r_v\bar\ell_v w_v}{1+\sum P_vw_v}.
\end{alignedat}
\label{eq:operator-group-features}
\end{equation}
For empty groups, TFA assigns zeros to all four features. TFA concatenates the four features from all groups into a fixed-length vector.

\section{Residual Time Correction}
\label{sec:time-correction}

TFA further refines the base execution time estimate using
predicted operator execution behaviors. It concatenates the
query representation, base prediction features, and grouped
operator features into a correction feature vector $u_q$,
and trains a LightGBM regressor $g$ to predict the log-time
residual.

\noindent\textbf{Residual Learning.}
Rather than predicting execution time from scratch, TFA learns
the residual between the measured log execution time and
the base log-time estimate. Specifically, the residual target
$\delta_q$ and final prediction $\widehat t_q$ are defined as:

\begin{equation}
\delta_q = \log t_q-b_q,
\qquad
\widehat t_q = \exp\left(b_q+g(u_q)\right).
\label{eq:time-correction}
\end{equation}
Here, $t_q$ is the measured execution time, $b_q$ is the base
log-time estimate, and $g(u_q)$ predicts the residual
correction. The correction thus adjusts the base estimate
multiplicatively on the execution-time scale.

\textbf{Q-error-oriented correction loss.}
LightGBM commonly uses L2 loss for regression. However,
L2 penalizes squared deviations on the log-time scale,
whereas Q-error directly measures multiplicative prediction
errors and treats overestimation and underestimation by
the same factor symmetrically. TFA therefore adopts a
hyperbolic cosine loss to better align residual learning
with the Q-error objective.
From Eq.~\ref{eq:time-correction}, the residual prediction
error is
$
\varepsilon_q
= g(u_q)-\delta_q
= \log\frac{\widehat t_q}{t_q}$,
and the corresponding Q-error is
$\mathrm{QE}_q=\exp(|\varepsilon_q|)$. TFA defines the
correction loss as:
\begin{equation}
L(\varepsilon_q)
= \cosh(\varepsilon_q)
= \frac{\mathrm{QE}_q+\mathrm{QE}_q^{-1}}{2}.
\label{eq:cosh-loss}
\end{equation}
TFA minimizes the mean loss over training queries. The loss
assigns equal penalties to overestimation and underestimation
by the same factor. TFA supplies LightGBM with the first and
second derivatives, $\sinh(\varepsilon_q)$ and
$\cosh(\varepsilon_q)$, respectively, to train the
correction model.

\noindent\textbf{{Training and Deployment.}}
To train the correction model on predictions representative
of unseen queries, TFA generates out-of-fold (OOF)
predictions for both the base predictor and operator models.
Specifically, for operator predictions, TFA trains the operator models on $K-1$ folds and predicts the held-out fold, applying
the same \texttt{execCount} adjustment and grouped
aggregation used at inference. For base predictions,
the historical features and execution times from the
other $K-1$ folds serve as the in-context examples for
predicting the held-out fold. TFA aligns the two sets of
OOF predictions by query ID and combines them with the
query representation to construct $u_q$. Each query's
measured execution time provides its residual target
$\delta_q$.
Without OOF, predictions on training queries would benefit
from the models having seen their execution records,
resulting in overly accurate base estimates and residual
targets that underestimate the corrections needed for unseen
queries.

For deployment, TFA retrains the operator models on all
training queries and uses their query-level records as
the foundation model's historical context. Given a new
query, TFA constructs $u_q$ from its base prediction
and operator features and applies the trained correction
model to obtain the final execution time estimate
$\widehat t_q$.

\section{Experimental Evaluation}
\label{sec:evaluation}
We evaluate TFA  against representative learned cost models.
Our evaluation examines end-to-end prediction accuracy (Section~\ref{sec:overall-accuracy}),
the contributions of key design components (Sections~\ref{sec:operator-representation-analysis}-\ref{sec:exp-ab}), computational
efficiency (Section~\ref{sec:computational-overhead}), and adaptability across data scales, hardware
instances, and database schemas (Section~\ref{exp:cross}).

\subsection{Experimental Setup}
\label{sec:experimental-setup}
\begin{table*}[!t]
  \centering
  \caption{Test-set Q-error. Bold marks the lowest value for each metric within each workload.}
  \label{tab:evaluation-overall-accuracy}
  \begingroup
\small
\renewcommand{\arraystretch}{0.96}
\setlength{\tabcolsep}{1.8pt}
\begin{minipage}[t]{0.485\linewidth}
\begin{tabular*}{\linewidth}[t]{@{\extracolsep{\fill}}lrrrrrr@{}}
\toprule
Method & Median & P90 & P95 & P99 & Mean & Max \\
\midrule
\multicolumn{7}{@{}l}{\textbf{JOB}} \\
QueryFormer & 1.279 & 2.757 & 4.164 & 16.454 & 2.092 & 91.399 \\
DACE & 1.807 & 8.719 & 19.195 & 57.101 & 4.910 & 157.482 \\
REQO & 2.568 & 15.218 & 29.797 & 77.793 & 7.065 & 208.476 \\
T3 & 1.386 & 8.491 & 14.480 & 96.970 & 5.904 & 824.329 \\
Zero-Shot & 2.505 & 10.453 & 17.263 & 57.951 & 5.425 & 227.826 \\
TFA & \textbf{1.126} & \textbf{2.482} & \textbf{4.106} & \textbf{12.546} & \textbf{1.731} & \textbf{27.316} \\
\midrule
\multicolumn{7}{@{}l}{\textbf{TPC-H}} \\
QueryFormer & 1.095 & 1.640 & 1.903 & 3.604 & 1.274 & 4.241 \\
DACE & 5.507 & 12.158 & 17.071 & 25.851 & 7.189 & 35.337 \\
REQO & 1.114 & 1.484 & 1.668 & 2.002 & 1.198 & 2.023 \\
T3 & 1.123 & 1.581 & 1.949 & 2.212 & 1.236 & 2.366 \\
Zero-Shot & 1.654 & 3.775 & 6.712 & 7.313 & 2.341 & 7.888 \\
TFA & \textbf{1.065} & \textbf{1.226} & \textbf{1.356} & \textbf{1.607} & \textbf{1.104} & \textbf{1.668} \\
\bottomrule
\end{tabular*}
\end{minipage}\hfill
\begin{minipage}[t]{0.485\linewidth}
\begin{tabular*}{\linewidth}[t]{@{\extracolsep{\fill}}lrrrrrr@{}}
\toprule
Method & Median & P90 & P95 & P99 & Mean & Max \\
\midrule
\multicolumn{7}{@{}l}{\textbf{CEB}} \\
QueryFormer & 1.408 & 3.460 & 4.641 & 14.101 & 2.398 & 37.547 \\
DACE & 1.792 & 4.553 & 8.157 & 27.211 & 3.143 & 30.109 \\
REQO & 2.302 & 4.793 & 6.185 & 17.594 & 3.168 & 22.327 \\
T3 & 1.538 & 5.406 & 10.817 & 36.389 & 3.283 & 44.586 \\
Zero-Shot & 3.654 & 8.949 & 10.509 & 15.673 & 4.744 & 21.083 \\
TFA & \textbf{1.234} & \textbf{2.470} & \textbf{3.321} & \textbf{5.093} & \textbf{1.595} & \textbf{10.056} \\
\midrule
\multicolumn{7}{@{}l}{\textbf{TPC-DS}} \\
QueryFormer & 1.154 & 2.167 & 4.004 & 67.014 & 5.360 & 1848.479 \\
DACE & 1.765 & 6.237 & 25.213 & 1197.353 & 70.876 & 8761.850 \\
REQO & 2.394 & 26.303 & 57.177 & 2097.012 & 83.519 & 11622.884 \\
T3 & 1.259 & 4.011 & 10.460 & 468.878 & 17.937 & 2926.394 \\
Zero-Shot & - & - & - & - & - & - \\
TFA & \textbf{1.059} & \textbf{1.412} & \textbf{1.752} & \textbf{4.172} & \textbf{1.607} & \textbf{191.637} \\
\bottomrule
\end{tabular*}
\end{minipage}
\endgroup

\end{table*}

\begin{table*}[!t]
  \centering
  \caption{Test-set Q-error under the default configuration.}
  \label{tab:default-config-accuracy}
  \begingroup
\small
\renewcommand{\arraystretch}{0.96}
\setlength{\tabcolsep}{1.8pt}
\noindent\makebox[\linewidth][s]{\begin{minipage}[t]{0.485\linewidth}
\begin{tabular*}{\linewidth}{@{\extracolsep{\fill}}lrrrrrr@{}}
\toprule
Method & Median & P90 & P95 & P99 & Mean & Max \\
\midrule
\multicolumn{7}{@{}l}{\textbf{JOB}} \\
QueryFormer & 1.068 & 1.407 & 1.700 & 3.843 & 1.202 & \textbf{8.252} \\
DACE & 1.539 & 6.270 & 8.684 & 21.236 & 3.992 & 280.229 \\
REQO & 1.524 & 6.914 & 10.721 & 22.162 & 4.137 & 259.154 \\
T3 & 1.276 & 5.187 & 7.978 & 49.738 & 109.099 & \(1.215\times10^{5}\) \\
Zero-Shot & 2.689 & 4.897 & 14.569 & 27.766 & 4.036 & 65.063 \\
TFA & \textbf{1.064} & \textbf{1.217} & \textbf{1.371} & \textbf{2.529} & \textbf{1.135} & 8.627 \\
\bottomrule
\end{tabular*}
\end{minipage}\hfill
\begin{minipage}[t]{0.485\linewidth}
\begin{tabular*}{\linewidth}{@{\extracolsep{\fill}}lrrrrrr@{}}
\toprule
Method & Median & P90 & P95 & P99 & Mean & Max \\
\midrule
\multicolumn{7}{@{}l}{\textbf{CEB}} \\
QueryFormer & 1.145 & 2.461 & 3.338 & 8.306 & 1.954 & 59.774 \\
DACE & 1.443 & 2.497 & 5.047 & 10.053 & 1.933 & 16.137 \\
REQO & 1.166 & 2.222 & 3.788 & 5.188 & 1.490 & 6.382 \\
T3 & 1.183 & 2.694 & 5.036 & 12.322 & 1.847 & 22.443 \\
Zero-Shot & 7.468 & 10.337 & 11.006 & 15.079 & 6.863 & 17.863 \\
TFA & \textbf{1.101} & \textbf{1.704} & \textbf{2.089} & \textbf{3.212} & \textbf{1.264} & \textbf{3.600} \\
\bottomrule
\end{tabular*}
\end{minipage}}
\endgroup

\end{table*}

\noindent\textbf{Workloads.}
We evaluate JOB~\cite{leis2015job}, CEB~\cite{negi2021flowloss},
TPC-H~\cite{tpch}, and TPC-DS~\cite{tpcds}. 
JOB and CEB share the IMDb database: JOB provides manually crafted
complex join queries, while CEB extends the workload with
diverse template-based queries.
For JOB, we use
extended benchmark queries from a published collection of
20,000 SQL records~\cite{yu2022hybridqo}. After removing
duplicate SQL statements, we retain 12,252 distinct queries.
CEB is a benchmark for cardinality estimation, featuring diverse query
templates and varying predicate values.
For CEB, we use its public dataset containing 3,133
queries~\cite{marcusceb3k}. For TPC-H and TPC-DS, we use
scale factor 1 and generate 1,100 and 8,000 query instances
using the official \texttt{qgen} and \texttt{dsqgen}
generators, respectively~\cite{tpch,tpcds}.

\noindent\textbf{Session Configurations.}
Each query instance is associated with a physical plan,
a session configuration, and a measured execution time.
We vary 30 session parameters described in
Section~\ref{sec:base-features}. Most parameter ranges
follow LlamaTune's published search space
~\cite{kanellis2022llamatune}. For memory and parallel
worker parameters, we use PGTune's recommendations for
data warehouse workloads~\cite{pgtune} to set upper bounds
based on the available memory and CPU cores. We then apply
Latin hypercube sampling (LHS) over these ranges to generate
one configuration per query instance. We retain only
successfully executed query instances.

\noindent\textbf{Baselines.}
We compare TFA with five representative learned cost models.
\textbf{QueryFormer}~\cite{zhao2022queryformer} encodes physical query plans using a tree-structured Transformer with height encoding and
 tree-biased attention.
\textbf{DACE}~\cite{liang2024dace} employs a lightweight Transformer with tree-structured attention to encode query plans and predict subplan costs in parallel. 
\textbf{REQO}~\cite{chang2026reqo} combines a bidirectional graph neural network with GRU aggregation and uncertainty-aware pairwise ranking for robust cost estimation and plan selection.
Designed for Umbra, \textbf{T3}~\cite{rieger2025t3} predicts per-tuple execution times for plan pipelines using decision trees and aggregates them into query-level estimates. We adapt PostgreSQL plans and traces to its pipeline interface while retaining its original implementation.
\textbf{Zero-Shot}~\cite{hilprecht2022zeroshot} represents query plans as directed graphs with transferable features and employs  bottom-up message passing to predict execution time. It is pretrained on diverse databases to generalize to unseen database instances without target-specific training.

\noindent\textbf{Training and Testing Protocol.}
We evaluate TFA under two
settings: \textbf{(1) None-Cross Evaluation:} we split 
the query instances of each workload into training,
validation, and test sets at an approximate ratio of 8:1:1.
We use the validation set to select feature-column permutations
and tune LightGBM hyperparameters in TFA. For the baselines,
we follow their original validation and tuning protocols. 
For ablation studies, we regenerate out-of-fold (OOF)
predictions whenever the inputs of the base or operator
models change, and retrain the correction model using
the resulting predictions. All variants use the same
data splits, hyperparameters, and random seed.
 \textbf{(2) Cross-Environment Evaluation:} we train models on source environments and evaluate their adaptation to target environments with progressively increasing numbers
of labeled target queries. The remaining target queries
are used for testing. TFA incorporates labeled target
queries into the frozen PTFM's in-context examples without
fine-tuning. DACE uses LoRA-based adaptation,
whereas other trainable baselines retrain on the source
training data augmented with labeled target queries.

For Zero-Shot~\cite{hilprecht2022zeroshot}, given its reliance on large-scale cross-database pretraining, we follow the original training protocol using its publicly released dataset from 18 source databases, excluding
IMDb and TPC-H to ensure that the target databases are
unseen during pretraining.
Since Zero-Shot does not support several TPC-DS operators,
such as \texttt{GroupAggregate}, it cannot parse and evaluate many queries, so we exclude it from TPC-DS evaluation.

\noindent\textbf{Implementation.} Unless otherwise specified,  we use PostgreSQL~13.23, a Docker container with a 64\,GB memory limit, an Intel Xeon Gold~6454S server with 64 physical CPU cores, and an RTX~5880 Ada GPU (48\,GB). For cross-instance transfer, we use four additional Docker containers on a separate Intel Xeon Gold~5220 server and pin them to 1, 2, 4, and 8 physical CPU cores, respectively. Each target Docker container runs PostgreSQL~13.23 and has a 64\,GB memory limit (Section~\ref{sec:cross-instance-transfer}). QueryFormer, DACE, and REQO train on GPU. T3 trains on the CPU. TFA uses GPU for the frozen model; its operator and correction models train on the CPU.
The correction model uses 200 boosting rounds, 31 leaves per tree at most, and learning rate 0.03. 

\noindent\textbf{Metrics.} 
We evaluate prediction accuracy using Q-error.
Let $t_q$ and $\widehat t_q$ denote the measured and predicted execution times of query $q$, respectively.  Q-error is defined as $Q(q)=\max\{\widehat t_q/t_q,\,t_q/\widehat t_q\}$.  We report the median, P90, P95, P99, mean, and maximum Q-error. 
We also evaluate inference efficiency by measuring
single-query latency and amortized batch inference
latency per query.

\begin{figure}[t]
  \centering
  \includegraphics[width=\linewidth]{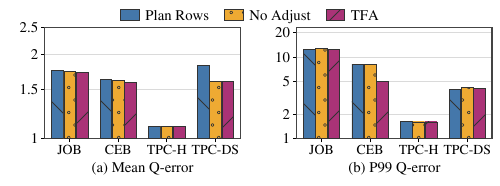}
  \Description{The left and right panels show mean and P99 Q-error, respectively, for Plan Rows, No Adjust, and TFA on JOB, CEB, TPC-H, and TPC-DS.}
  \caption{Operator modeling analysis}
  \label{fig:operator-representation-analysis}
\end{figure}

\subsection{End-to-End Evaluation}
\label{sec:overall-accuracy}
Table~\ref{tab:evaluation-overall-accuracy} shows that TFA achieves the lowest Q-errors across all four workloads. The low median errors of QueryFormer and T3 on TPC-DS show that they predict many queries accurately, while their much higher P99 errors reveal large errors on a small subset. DACE and REQO severely overestimate some very short TPC-DS queries.  Among the queries with the largest Q-errors, REQO gives very similar estimates on TPC-DS and the same estimate within each of JOB and CEB. DACE also predicts similar times across TPC-H queries and consistently underestimates their execution times. 
T3 multiplies the predicted time per input row by the estimated number of input rows from the optimizer,  making its predictions sensitive to cardinality errors. On JOB, T3's largest errors occur on queries with parallel execution or joins that its pipeline format cannot represent directly. 
Database configurations can also change execution time for the same plan. Zero-Shot omits both database configurations and operator execution counts. It overestimates many CEB queries and underestimates some long JOB queries. Overall, TFA provides more reliable query execution time predictions across all four workloads.

\noindent\textbf{Prediction Accuracy under Default Settings.} To examine whether TFA's advantages extend beyond capturing varying database configurations, we rerun the JOB and CEB workloads under the default PostgreSQL configuration to collect query instance features. We reuse the same frozen Zero-Shot model and retrain the other models using their original data splits. 
As shown in Table~\ref{tab:default-config-accuracy}, TFA also performs best on most metrics under the default configuration.

\subsection{Operator Modeling Analysis}
\label{sec:operator-representation-analysis}

\subsubsection{Impact on Query-level Prediction} We evaluate the contributions of \texttt{rowsPerExec}
prediction and \texttt{execCount} adjustment.
\textbf{Plan Rows} replaces predicted \texttt{rowsPerExec}
with optimizer-estimated \texttt{Plan Rows}, while
\textbf{No Adjust} omits top-down \texttt{execCount}
adjustment. All variants use the same query features,
base predictions, and operator models.
Figure~\ref{fig:operator-representation-analysis}
shows that replacing \texttt{Plan Rows} with predicted
\texttt{rowsPerExec} reduces mean Q-error on all four workloads.
P99 falls on CEB, stays close on JOB and TPC-H, and rises on TPC-DS.
Top-down \texttt{execCount} adjustment lowers both metrics on JOB and CEB.
It lowers mean on TPC-H and P99 on TPC-DS, with little change in the other metric on each workload.

\begin{figure}[!t]
  \centering
  \includegraphics[width=\linewidth]{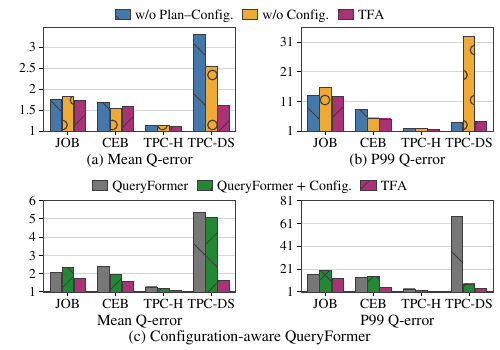}
  \Description{Grouped bar charts show mean and P99 Q-error on JOB, CEB, TPC-H, and TPC-DS. Panels (a) and (b) compare TFA and its two configuration ablations. Panel (c) compares QueryFormer, QueryFormer + Config., and TFA. All charts use linear axes, with bars starting at one and TFA on the right in each group.}
  \caption{Configuration representation analysis}
  \label{fig:configuration-representation-analysis}
\end{figure}

\subsubsection{Operator Prediction Errors}
Table~\ref{tab:operator-execution-diagnostics} reports
the mean Q-error of operator predictions.
We compare row estimates against \texttt{Actual Rows}
on executed nodes and execution counts against
\texttt{Actual Loops}. For execution counts, we report Q-error
separately for nodes whose predictions change after rule-based adjustment.
Compared with \texttt{Plan Rows}, predicted
\texttt{rowsPerExec} substantially reduces mean Q-error
across all four workloads. Top-down \texttt{execCount}
adjustment also reduces mean Q-error across all workloads,
with larger improvements for adjusted nodes.

\begin{table}[t]
  \centering
  \small
  \renewcommand{\arraystretch}{0.91}
  \setlength{\tabcolsep}{1pt}
  \caption{Q-error for \textit{rowsPerExec} and \textit{execCount} estimates.}
  \label{tab:operator-execution-diagnostics}
  \begin{tabular*}{\linewidth}{@{\extracolsep{\fill}}lccc@{}}
  \toprule
  Workload & & \multicolumn{2}{c}{\texttt{execCount}} \\
  \cmidrule(l){3-4}
  & \shortstack{\texttt{Plan Rows}\\$\to$ \texttt{rowsPerExec}}
  & \shortstack{Predict\,$\to$\,Adjusted\\(all nodes)}
  & \shortstack{Predict\,$\to$\,Adjusted\\(adjusted nodes)} \\
  \midrule
  JOB & $3186.585 \to 1555.210$ & $7.095 \to 6.874$ & $16.549 \to 15.244$ \\
  CEB & $35645.550 \to 60.645$ & $30.829 \to 30.291$ & $51.138 \to 47.747$ \\
  TPC-H & $380.892 \to 11.137$ & $1.222 \to 1.210$ & $1.211 \to 1.064$ \\
  TPC-DS & $1001.150 \to 123.781$ & $2.317 \to 2.308$ & $1.805 \to 1.509$ \\
  \bottomrule
\end{tabular*}

\end{table}

\subsection{Configuration Representation Analysis}
\label{sec:configuration-representation-analysis}
To evaluate the contributions of database configuration
features and their interactions with query plans, we compare
TFA with two variants. \textbf{w/o Plan--Config.} removes
the \emph{Plan--configuration interactions} from the query
representation. \textbf{w/o Config.} additionally removes
the \emph{Database configuration} features from the query
representation.
Figure~\ref{fig:configuration-representation-analysis}(a-b) shows the result. 
Adding database configuration features (w/o Config.\ vs.\ TFA)
reduces P99 Q-error across all four workloads and mean
Q-error on JOB, TPC-H, and TPC-DS, with a slight increase
on CEB. The largest improvements occur on TPC-DS.
Further adding plan--configuration interaction features
(w/o Plan--Config.\ vs.\ TFA) reduces mean Q-error across
all workloads and P99 Q-error on JOB, CEB, and TPC-H,
while maintaining comparable P99 accuracy on TPC-DS.
These results demonstrate the importance of explicitly
modeling database configurations and their interactions
with query plans for accurate execution time prediction.

\textbf{Comparison with configuration-aware QueryFormer.}
To further examine whether configuration features alone explain
TFA's advantage, we augment QueryFormer's execution time
prediction head with TFA's query-level configuration
features. 
Figure~\ref{fig:configuration-representation-analysis}(c) shows the result.
TFA achieves lower mean and P99 Q-error than
QueryFormer + Config. across all four workloads.

\subsection{Ablation Study}
\label{sec:exp-ab}
\subsubsection{Component Ablation}
\label{sec:core-components}
\begin{figure}[t]
  \centering
  \includegraphics[width=\linewidth]{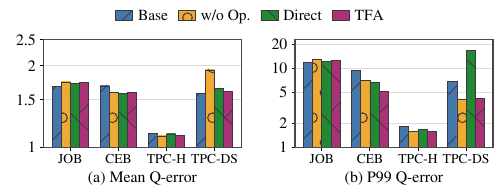}
  \Description{Two panels compare Base, w/o Op., Direct, and TFA on JOB, CEB, TPC-H, and TPC-DS. The left and right panels show mean and P99, respectively. Both panels use logarithmic vertical axes and a bar baseline of one.}
  \caption{Core component comparison}
  \label{fig:core-components}
\end{figure}

We compare TFA with three variants on the same test queries as
Table~\ref{tab:evaluation-overall-accuracy}. \textbf{Base} uses the point
estimate from the frozen tabular foundation model. \textbf{w/o Op.} removes
grouped operator features from the residual correction model's inputs.
\textbf{Direct} changes LightGBM's prediction target from the log execution
time residual to log execution time. We fit the LightGBM models on the same
training split with the same loss and hyperparameters.
Figure~\ref{fig:core-components} reports mean and P99 Q-error.

\textbf{Base prediction.} JOB provides the largest labeled history for in-context
learning, giving the base predictor more examples of the
relationship between query features and execution time.
Base already performs well on JOB, and full TFA yields
slightly higher mean and P99 Q-error. On the other
workloads, TFA substantially reduces P99 Q-error and
also lowers mean Q-error on CEB, while mean Q-error
remains comparable on TPC-H and TPC-DS.

\textbf{Operator features.} Adding  operator features reduces mean Q-error on
JOB and TPC-DS, while leaving it largely unchanged on
CEB and TPC-H. For P99, it reduces Q-error on JOB and
CEB, with little change on TPC-H and TPC-DS. The largest reduction in mean
Q-error occurs on TPC-DS.

\textbf{Residual learning.} With the same inputs as Direct, TFA reduces both
mean and P99 on TPC-H and TPC-DS. Using the base estimate as the starting
point for correction yields the largest improvement in tail accuracy on
TPC-DS.

\begin{figure}[t]
  \centering
  \includegraphics[width=\linewidth]{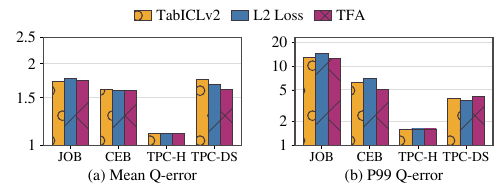}
  \Description{The left and right panels show mean and P99 Q-error, respectively, for TabICLv2, L2 Loss, and TFA on JOB, CEB, TPC-H, and TPC-DS.}
  \caption{Ablation on base point estimate and correction loss.}
  \label{fig:q-error-oriented-prediction}
\end{figure}

\subsubsection{Q-error-oriented prediction ablation}
\label{sec:q-error-oriented-prediction}
We evaluate the two Q-error-oriented designs in TFA:
base point estimation and residual correction loss.
For point estimation, we compare the proposed estimate
in Eq.~\eqref{eq:base-time-decision} with  the original \textbf{TabICLv2} method. For residual correction, we compare the
proposed cosh loss with LightGBM's default \textbf{L2 Loss}.
Figure~\ref{fig:q-error-oriented-prediction} reports the results.
The proposed point estimation reduces mean Q-error
most notably on TPC-DS and lowers P99 Q-error on JOB and CEB.
Compared with L2 loss, the cosh loss reduces mean
Q-error across all four workloads, while its impact
on P99 varies across workloads. Overall, the results
demonstrate the benefits of adapting both point
estimation and residual learning to the Q-error
objective.
\begin{figure}[t]
  \centering
  \includegraphics[width=\linewidth,trim=0 4bp 0 1bp,clip]{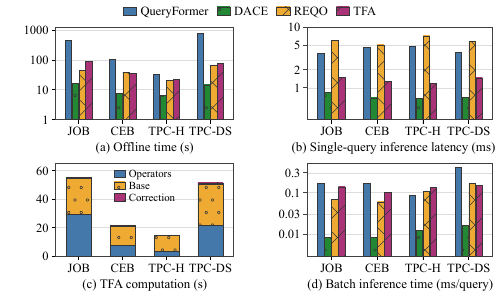}
  \Description{Four panels compare recorded offline pipeline costs, optimized single-query latency, TFA stage computation, and optimized batch-amortized inference on four workloads.}
  \caption{Offline and inference times analysis}
  \label{fig:inference-overhead}
\end{figure}

\subsection{Computational Overhead}
\label{sec:computational-overhead}

\noindent\textbf{Offline Preparation.}
We measure offline preparation time, including input
processing, model training, validation, test prediction,
and result checking and saving.
Figure~\ref{fig:inference-overhead}(a)
compares the total time across methods, showing that TFA
is comparable to REQO and incurs less overhead than
QueryFormer. Figure~\ref{fig:inference-overhead}(c)
breaks down TFA's computation, showing that operator
model training, context preparation, and OOF prediction
account for most of the cost, while residual correction
takes relatively little time.

\noindent\textbf{Inference Latency.}
We measure inference latency from receiving a query's
features to returning its prediction. After warmup, we select
32 test queries per workload, stratified by plan node
count, and run each query three times. We report the
median latency across queries. For batch inference,
we process up to 512 queries per batch and report the
amortized latency per query. TFA achieves single-query
latency of 1.18--1.51\,ms, lower than QueryFormer and
REQO across all workloads. Its amortized batch latency
is 0.102--0.153\,ms per query, lower than QueryFormer
on JOB, CEB, and TPC-DS and lower than REQO only on
TPC-DS. DACE achieves the lowest latency in both settings.

\begin{figure}[t]
  \centering
  \includegraphics[width=\linewidth]{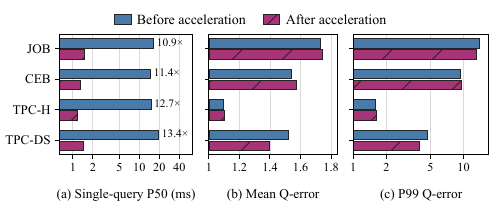}
  \Description{Three panels compare P50 single-query inference latency, mean Q-error, and P99 Q-error before and after inference optimization on JOB, CEB, TPC-H, and TPC-DS.}
  \caption{The effect of inference optimization.}
  \label{fig:inference-optimization-comparison}
\end{figure}

\noindent\textbf{Effect of Inference Optimizations.}
We compare TFA with and without the inference optimizations
introduced in Section~\ref{sec:base-prediction}. As shown in Figure~\ref{fig:inference-optimization-comparison}, the
optimizations reduce P50 single-query latency by
10.9--13.4$\times$ across workloads,
while maintaining comparable prediction accuracy.

\subsection{Cross-Environment Evaluation}
\label{exp:cross}

We evaluate models trained in the end-to-end setting
(Table~\ref{tab:evaluation-overall-accuracy}) across
different data scales, hardware instances, and databases.
We progressively increase the number of labeled target
queries.
With zero target labels, models directly use their
source-trained versions. TFA adapts by adding labeled target
queries to the frozen PTFM's context, while other
methods follow their respective model adaptation strategies, as stated in the training  protocol in Section~\ref{sec:experimental-setup}.

\begin{figure}[t]
  \centering
  \includegraphics[trim=0 1 0 1,
    clip, width=\linewidth]{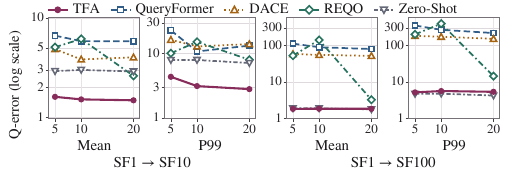}
  \Description{Four panels show mean and P99 Q-error for TFA, QueryFormer, DACE, REQO, and Zero-Shot. The first two panels show transfer from SF1 to SF10, and the last two show transfer from SF1 to SF100.}
  \caption{Effect of target labels on cross-scale transfer.}
  \label{fig:cross-scale-transfer}
\end{figure}

\begin{figure*}[!t]
  \centering
  \includegraphics[width=\linewidth]{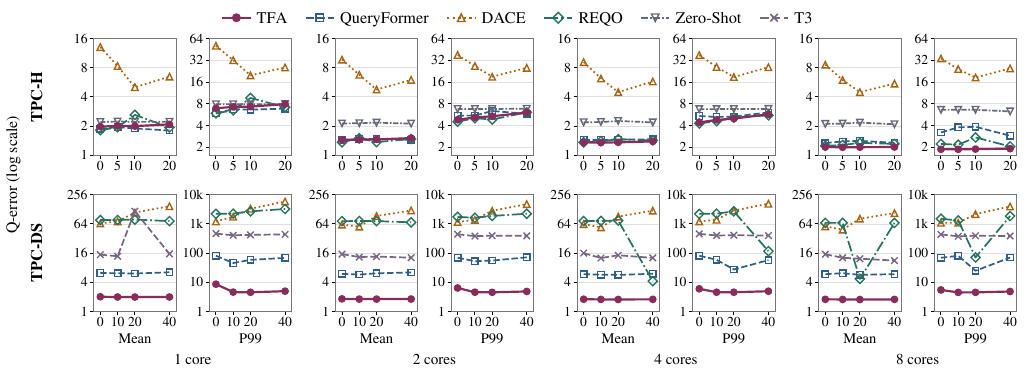}
  \Description{Mean and P99 Q-error for TFA, QueryFormer, DACE, REQO, and T3 across TPC-DS SF1 target instances. Columns show different CPU allocations, and the horizontal axis shows the number of labeled target queries.}
  \caption{Effect of target labels on cross-instance transfer.}
  \label{fig:cross-instance-transfer}
\end{figure*}

\begin{figure*}[!t]
  \centering
  \includegraphics[width=0.86\linewidth,trim=0 8bp 0 4bp,clip]{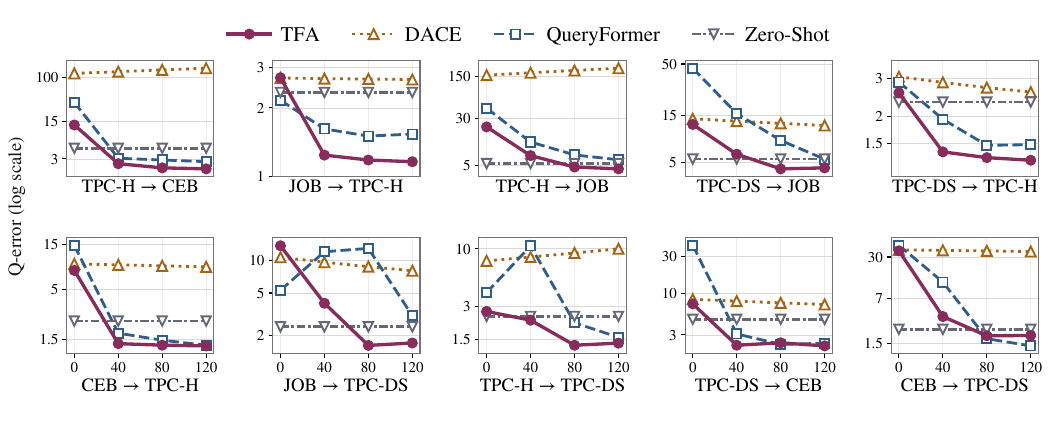}
  \Description{Ten panels plot mean Q-error for TFA, DACE, QueryFormer, and Zero-Shot at four target budgets. The horizontal axis gives the cumulative count of labeled target queries, and each panel uses its own logarithmic vertical scale. Panel titles give the source and target workloads.}
  \caption{Effect of target labels on mean Q-error in cross-database transfer.}
  \label{fig:cross-schema-transfer}
\end{figure*}

\subsubsection{Cross-Scale Transfer}
\label{sec:cross-scale-transfer}

Figure~\ref{fig:cross-scale-transfer} reports the result transferring from TPC-H SF1 to SF10 and SF100.
On SF10, TFA achieves the lowest mean and P99 Q-error
across all label budgets.
On SF100, TFA achieves mean Q-error comparable to
Zero-Shot, while Zero-Shot has slightly lower P99.
This may partly reflect Zero-Shot's large-scale
pretraining across diverse databases and data scales.
QueryFormer shows limited improvement as target labels
increase, particularly on SF100. DACE benefits from
additional target labels but retains relatively high
errors. REQO exhibits unstable performance, with
substantial improvements only at the largest label
budget on SF100.

\subsubsection{Cross-Instance Transfer}
\label{sec:cross-instance-transfer}
We evaluate TPC-H and TPC-DS at SF1 on four target
instances with 1, 2, 4, and 8 physical CPU cores. 
Figure~\ref{fig:cross-instance-transfer} reports the result.
TFA achieves the lowest mean and P99 Q-error across
all instances and label budgets on TPC-DS, substantially
outperforming the other methods. On TPC-H, where
prediction errors are generally lower and differences
among methods are smaller, TFA remains competitive
and consistently outperforms Zero-Shot in both mean
and P99 Q-error. It achieves the lowest errors on
the 8-core instance across all label budgets.
These results demonstrate TFA's effectiveness across
hardware instances, particularly on the more challenging
TPC-DS workload.

\subsubsection{Cross-Database Transfer}
\label{sec:cross-database-transfer}
We evaluate ten transfer directions among JOB, CEB,
TPC-H, and TPC-DS, excluding transfers between JOB
and CEB, which share the IMDb database.
Figure~\ref{fig:cross-schema-transfer} reports the result.
Without target labels, Zero-Shot achieves the lowest
mean Q-error across most transfer directions.
 Adding the first batch of target labels substantially reduces
TFA's mean Q-error in all ten directions. With 80 or 120 labeled queries, TFA achieves the lowest mean Q-error in most directions, while QueryFormer performs best on CEB-to-TPC-DS. These results demonstrate TFA's ability to adapt to new databases
with a small number of labeled queries while keeping
all model parameters frozen.

\section{Conclusion}
\label{sec:conclusion}

Accurate query execution time prediction requires capturing operator execution dependencies and configuration-dependent costs, while adapting to changing database environments.
This paper presents TFA, which combines a frozen tabular
foundation model with database-specific execution modeling to address these challenges. Experiments show that TFA achieves strong prediction accuracy across workloads while providing millisecond-scale inference. Unlike existing learned  cost models that rely on fine-tuning or retraining to adapt to out-of-distribution (OOD) environments, TFA leverages in-context learning to incorporate a small number of labeled target queries without updating model parameters.
Extensive cross-environment evaluations demonstrate its effective
adaptation across data scales, hardware, and
database schemas.

\urlstyle{rm}
\makeatletter
\newif\iftfa@bibbalanced
\AddToHook{cmd/bibitem/before}{\iftfa@bibbalanced\else
    \ifnum\value{page}=\getpagerefnumber{TotPages}\relax
      \if@firstcolumn
        \global\tfa@bibbalancedtrue
        \balance
        \global\@ACM@balancefalse
      \fi
    \fi
  \fi
}
\makeatother
\bibliographystyle{ACM-Reference-Format}
\newcommand{\showDOI}[1]{\unskip}
\bibliography{references}
\end{document}